\documentclass[11pt,a4paper,twoside]{article}
\pdfoutput=1

\usepackage[a4paper,left=0.9in,right=0.9in,top=0.85in,bottom=1in,marginparwidth=0pt]{geometry}
\usepackage{newpxtext}
\usepackage[vvarbb]{newpxmath}
\usepackage{amsmath,amsthm,mathtools}
\usepackage{thm-restate}
\usepackage{xspace}

\usepackage[T1]{fontenc}
\usepackage[utf8]{inputenc}

\usepackage[tracking=true,protrusion=true,expansion=true]{microtype}
\usepackage{enumitem}
\setlist{itemsep=2pt,topsep=5pt,parsep=0pt}
\usepackage{comment}

\usepackage{xcolor}
\definecolor{accent}{HTML}{1D4E89}
\definecolor{accentmuted}{HTML}{5B84B1}
\definecolor{ink}{HTML}{1A1A1A}
\definecolor{muted}{HTML}{5A5A5A}
\color{ink}

\colorlet{figA}{accent}
\definecolor{figB}{HTML}{C8551A}
\definecolor{figC}{HTML}{6B4C9A}
\definecolor{figD}{HTML}{3E8E6A}

\newtheoremstyle{plain}{0.9\baselineskip}{0.9\baselineskip}{\itshape}{0pt}{\bfseries\color{accent}}{.}{0.6em}{}
\newtheoremstyle{definition}{0.9\baselineskip}{0.9\baselineskip}{\normalfont}{0pt}{\bfseries\color{accent}}{.}{0.6em}{}
\theoremstyle{plain}
\usepackage{thm-restate}
\usepackage{thmtools}

\makeatletter
\newskip\thmt@rst@savedskip
\let\thmt@rst@storecounters@orig\thmt@rst@storecounters
\def\thmt@rst@storecounters#1{%
  \thmt@rst@savedskip\lastskip
  \thmt@rst@storecounters@orig{#1}%
  \ifvmode\ifdim\thmt@rst@savedskip=\z@\else
    \nobreak\vskip-\thmt@rst@savedskip\vskip\thmt@rst@savedskip
  \fi\fi
}
\makeatother

\usepackage{titlesec}
\titleformat{\section}{\normalfont\Large\bfseries\color{accent}}{\thesection}{0.6em}{}
\titleformat{\subsection}{\normalfont\large\bfseries\color{accent}}{\thesubsection}{0.6em}{}
\newcommand{\paragraphcolor}{\color{accent}}
\titleformat{\paragraph}[runin]{\normalfont\bfseries\paragraphcolor}{}{0pt}{}[\ ]
\titlespacing*{\section}{0pt}{1.8em}{0.8em}
\titlespacing*{\subsection}{0pt}{1.4em}{0.6em}
\titlespacing*{\paragraph}{0pt}{1.4em}{0.8em}

\usepackage[labelfont={bf,color=accent},font=small,labelsep=period]{caption}

\usepackage{fancyhdr}
\fancypagestyle{plain}{%
  \fancyhf{}
  \fancyfoot[C]{\footnotesize\color{muted}\thepage}
  
}

\makeatletter
\renewenvironment{proof}[1][\proofname]{\par\pushQED{\qed}%
  \renewcommand{\paragraphcolor}{\color{ink}}%
  \normalfont\topsep6\p@\@plus6\p@\relax
  \trivlist
  \item[\hskip\labelsep\color{accent}\bfseries #1\@addpunct{.}]\ignorespaces
}{\popQED\endtrivlist}
\makeatother
\newenvironment{claimproof}[1][\proofname]{%
  \begin{proof}[#1]%
}{%
  \end{proof}%
}

\usepackage{xparse}

\makeatletter
\def\algpx@commentColor{black}
\makeatother

\makeatletter
\newcommand{\@authorlist}{}
\newcounter{authorcount}
\RenewDocumentCommand{\author}{m g g}{%
  \ifnum\value{authorcount}>0 \g@addto@macro\@authorlist{\hspace{2.5em}}\fi
  \stepcounter{authorcount}%
  \g@addto@macro\@authorlist{%
    \begin{minipage}[t]{0.42\textwidth}\centering
      \textbf{#1}%
      \IfNoValueTF{#2}{}{\\[3pt]{\small\itshape #2}}%
      \IfNoValueTF{#3}{}{\\[2pt]{\small\href{mailto:#3}{\nolinkurl{#3}}}}%
    \end{minipage}%
  }%
}
\newcommand{\@fundingextra}{}
\newcommand{\keywords}[1]{\renewcommand{\@keywordstext}{#1}}
\newcommand*{\@keywordstext}{}
\newcommand{\funding}[1]{\renewcommand{\@fundingtext}{#1}}
\newcommand*{\@fundingtext}{}

\renewcommand{\maketitle}{%
  \begingroup
  \thispagestyle{plain}
  \begin{center}
    {\fontsize{19}{23}\selectfont\bfseries\color{accent}\@title\par}
    \vspace{1.3em}
    {\setlength{\lineskip}{1.6em}\@authorlist\par}
  \end{center}
  \vspace{1.3em}
  {\color{accent}\hrule height0.6pt}
  \endgroup
}

\renewenvironment{abstract}{%
  \vspace{1.2em}
  \noindent{\bfseries\scshape\color{accent}\small Abstract}\par\vspace{0.5em}
  \small\noindent\ignorespaces
}{%
  \par\vspace{1.2em}
  \small
  \ifx\@keywordstext\@empty\else\noindent{\bfseries\color{accent}Keywords.}~\@keywordstext\par\vspace{4pt}\fi
  \ifx\@fundingtext\@empty\else\noindent{\bfseries\color{accent}Funding.}~\@fundingtext\@fundingextra\par\vspace{4pt}\fi
  \vspace{0.6em}
  {\color{accent}\hrule height0.6pt}
  \vspace{1.6em}
}
\makeatother

\usepackage[colorlinks,linkcolor=accent,citecolor=accent,urlcolor=accent,anchorcolor=accent,filecolor=accent]{hyperref}

\makeatletter
\ifdefined\keywords\else
  \RenewDocumentCommand{\author}{m g g}{%
    \gdef\@author{#1\IfValueT{#2}{\\ \small #2}\IfValueT{#3}{\\ \small\texttt{#3}}}}
\fi
\makeatother

\usepackage{hyperref}
\usepackage[nameinlink,capitalise]{cleveref}

\newcommand{\define}{:=}
\newcommand{\OPT}{\textsc{Opt}\xspace}
\newcommand{\gC}{\mathcal{C}}
\DeclarePairedDelimiter{\set}{\{}{\}}
\DeclarePairedDelimiter{\abs}{\lvert}{\rvert}
\makeatletter
\@ifundefined{theorem}{\newtheorem{theorem}{Theorem}}{}
\@ifundefined{lemma}{\newtheorem{lemma}[theorem]{Lemma}}{}
\@ifundefined{claim}{\newtheorem{claim}[theorem]{Claim}}{}
\@ifundefined{corollary}{\newtheorem{corollary}[theorem]{Corollary}}{}
\@ifundefined{observation}{\newtheorem{observation}[theorem]{Observation}}{}
\makeatother
\crefname{claim}{Claim}{Claims}
\crefname{figure}{Figure}{Figures}

\usepackage{tikz}
\ifdefined\claimproof\else\newenvironment{claimproof}{\begin{proof}}{\end{proof}}\fi
\providecolor{figA}{HTML}{1D4E89}
\providecolor{figB}{HTML}{C8551A}

\title{Generalized $k$-server is competitive on~arbitrary~metrics}
\author{Marcin Bienkowski$^*$}{University of Wroc{\l}aw, Poland}{marcin.bienkowski@cs.uni.wroc.pl}
\date{}
\makeatletter\clubpenalty=10000\@clubpenalty=10000\makeatother

\usepackage{needspace}

\begin{document}

\maketitle
\begingroup\renewcommand{\thefootnote}{$*$}\footnotetext{This work has been supported by Polish National Science Centre grant 2022/45/B/ST6/00559.}\endgroup

\begin{abstract}
In the generalized $k$-server problem, each of $k$ servers moves in its own metric space. A request consists of one point from each space, and it is served once some server is at the requested point of its space. The goal is to minimize the total distance traveled by all servers. We show that, for every $k$ and every choice of the metric spaces, there is a deterministic online algorithm whose competitive ratio depends only on $k$. Previously, such a result was known for arbitrary metric spaces only for $k = 2$ (Sitters and Stougie, J.~ACM 2006). For the special case of the weighted $k$-server problem, it was also known for $k=3$ (Faghfoor Maghrebi and Zhang, 2026).
\end{abstract}

%%%%%%%%%%%%%%%%%%%%%%%%%%%%%%%%%%%%%%%%%%%%%%%%%%%%%%%%%%%%%%%%%%%%%%%%%%%%%%%%%%%%%%%%%%%

\section{Introduction}\label{sec:intro}

In the generalized $k$-server problem, introduced by Koutsoupias and Taylor~\cite{KouTay04}, server $i \in \set{1,\dots,k}$ moves in its own metric space $(M_i,d_i)$. A request consists of one point from each space, and it is served once some server $i$ stands at the requested point of~$M_i$. An online algorithm has to serve each request before it learns the next one, and the goal is to minimize the total distance traveled by all servers. We compare the cost of an algorithm to the cost $\OPT$ of an optimal offline solution; the \emph{competitive ratio} is the worst-case ratio between these two costs. The main question is whether the competitive ratio can depend on $k$ alone.

\paragraph{Previous results.}

For $k=2$, the answer is positive: Sitters, Stougie and de Paepe~\cite{SiStPa03} and Sitters and Stougie~\cite{SitSto06} gave algorithms with a constant ratio on every pair of metric spaces, and Sitters~\cite{Sitter14} proved that the generalized work function algorithm achieves a constant ratio as well.

For $k \geq 3$, ratios independent of the metric spaces were known only in special cases. One of them is the classical $k$-server problem~\cite{MaMcSl90}, where all spaces are equal and each request names the same point in all of them. For this problem, Koutsoupias and Papadimitriou~\cite{KouPap95} proved a ratio of $2k-1$ on every metric space, and Coester et al.~\cite{CoKoZb26} recently improved it to the optimal ratio of~$k$. Bansal et al.~\cite{BaElKN18} studied uniform metric spaces, where all distances between different points are equal. They gave a deterministic $O(k \cdot 2^k)$-competitive algorithm, which almost matches the lower bound of $2^k-1$ due to Koutsoupias and Taylor~\cite{KouTay04}. For the case where the distances in different uniform spaces may differ, they gave another algorithm, whose competitive ratio is doubly exponential in~$k$. Generalized $k$-server on uniform metric spaces was further studied in~\cite{BiJeSc19,BiMoCh26,ChFoKo21,ChiVis20,Hwang26}.

Another special case is the weighted $k$-server problem, introduced by Fiat and Ricklin~\cite{FiaRic94}, where the spaces are copies of one metric space scaled by factors called weights, and each request names the same point in all of them. It was further studied in~\cite{AyChSh24,AyyChi21,BaElKo17,BiMoCh26,ChiVis20,ChrSga04,GuKuPa23,Hwang26}. Already on uniform metric spaces, its deterministic ratio is at least doubly exponential in~$k$~\cite{BaElKo17}. Very recently, Faghfoor Maghrebi and Zhang~\cite{FagZha26} obtained a constant ratio for $k=3$ on every metric space. For larger~$k$, they obtained a ratio depending only on $k$ when all servers except the most expensive one have equal weights.

\paragraph{Our result.}

We show that the answer is positive for every~$k$.

\begin{theorem}\label{thm:main}
    There is a function $f$ such that, for every $k \geq 1$, every choice of $k$ metric spaces and every initial configuration, there is a deterministic online algorithm for generalized $k$-server whose cost is at most $f(k) \cdot \OPT$ on every input.
\end{theorem}

The bound contains no additive term. The function $f$ resulting from our proof grows very fast, and we made no attempt to optimize it. The algorithm also works for requests that name points only in some of the spaces.

\paragraph{Our techniques.}

By a theorem of Sitters and Stougie~\cite{SitSto06}, it is sufficient to construct an online algorithm with the following property: for every choice of $m$ pairwise independent offline solutions, its cost is at most a constant times the sum of $\OPT$ and their total cost. Here, $m$ is a constant of our choice, the solutions may start anywhere, and \emph{independent} means, roughly, that they are far from each other. For $k=2$, they showed that three such solutions can be combined into one solution that uses a single server, and that a simple online algorithm is competitive against $\OPT$ plus the cost of such a solution. Faghfoor Maghrebi and Zhang~\cite{FagZha26} extended both steps to the weighted $k$-server problem. For every~$k$, they combined independent solutions into one solution that uses $k-1$ copies of the cheapest server. They gave an online algorithm that is competitive against $\OPT$ plus the cost of such a solution when all servers except the most expensive one have equal weights. For $k=3$ and arbitrary weights, they did the same with the two cheapest servers. Their proofs of both steps use the common metric.

We follow the same approach. In particular, as in~\cite{FagZha26}, our online algorithm guesses the cost, treats points close to the initial configuration differently from the remaining ones, and combines several candidate algorithms. However, we need new arguments for both steps.
\begin{itemize}
    \item We show that sufficiently many paths, i.e., solutions that may skip some requests, can be combined into one solution whose cost is at most a constant times their total cost, provided that each request is served by all these paths except for a bounded number of them (\cref{sec:merging}). For two weighted servers in a common metric space, such a result was shown in~\cite[Theorem~4.1]{FagZha26}; our proof is different. To obtain such paths, we extend the arguments used for $k=2$ in~\cite[Section~3]{SitSto06} and for $k=3$ in~\cite[Lemma~4.3]{FagZha26}. Among sufficiently many pairwise independent solutions, we can choose many whose $i$-th servers, for some fixed~$i$, are at pairwise different points at each request. Thus, at most one of them serves a given request by server~$i$, and the other ones serve it by the remaining $k-1$ servers.

    The main difficulty is that the same path may serve two consecutive requests by different servers, and thus, for each request, we have to choose the server that serves it. We make these choices using a game between an adversary and a solver, described in \cref{sec:merging}.
    \item Let $\beta$ be the minimum cost of a solution that uses $k-1$ servers and may start anywhere. We give an algorithm competitive against $\OPT+\beta$ (\cref{sec:online}). The difficulty is that the solution of cost~$\beta$ may start far from the initial configuration, and then it may be impossible to serve all requests at cost $O(\OPT+\beta)$ using only $k-1$ servers that start at their initial positions. For example, let $k=3$, let all spaces be real lines, and let all servers start at~$0$. For a large number~$D$, consider the requests $(0,D,D)$, $(D,0,D)$ and $(D,D,1)$. Then, $\beta=0$, as servers $1$ and~$2$ serve all requests if they start at~$D$, and $\OPT=1$, as it is sufficient to move server~$3$ to~$1$ at the last request. However, if we do not use server~$i$, then the $i$-th request forces another server to move from $0$ to~$D$.

    To deal with this problem, we remove from the requests all points that are far from the initial configuration. The optimal solution does not use these points. A similar restriction to balls around the initial positions is used in~\cite[Section~6]{FagZha26}. The next steps are new. If the solution of cost $\beta$ uses the removed points, then we allow it to skip the requests from which a point was removed, and we look for another solution for the resulting requests. Among the solutions found in this way, we keep only some, so that each request is skipped by at most $k-1$ of them. After repeating this a bounded number of times, we can combine the solutions that we kept into one that uses $k-1$ servers, serves all requests and stays close to the initial configuration. This allows us to use induction on the number of servers. A more detailed proof idea is given in \cref{sec:online-idea}.
\end{itemize}

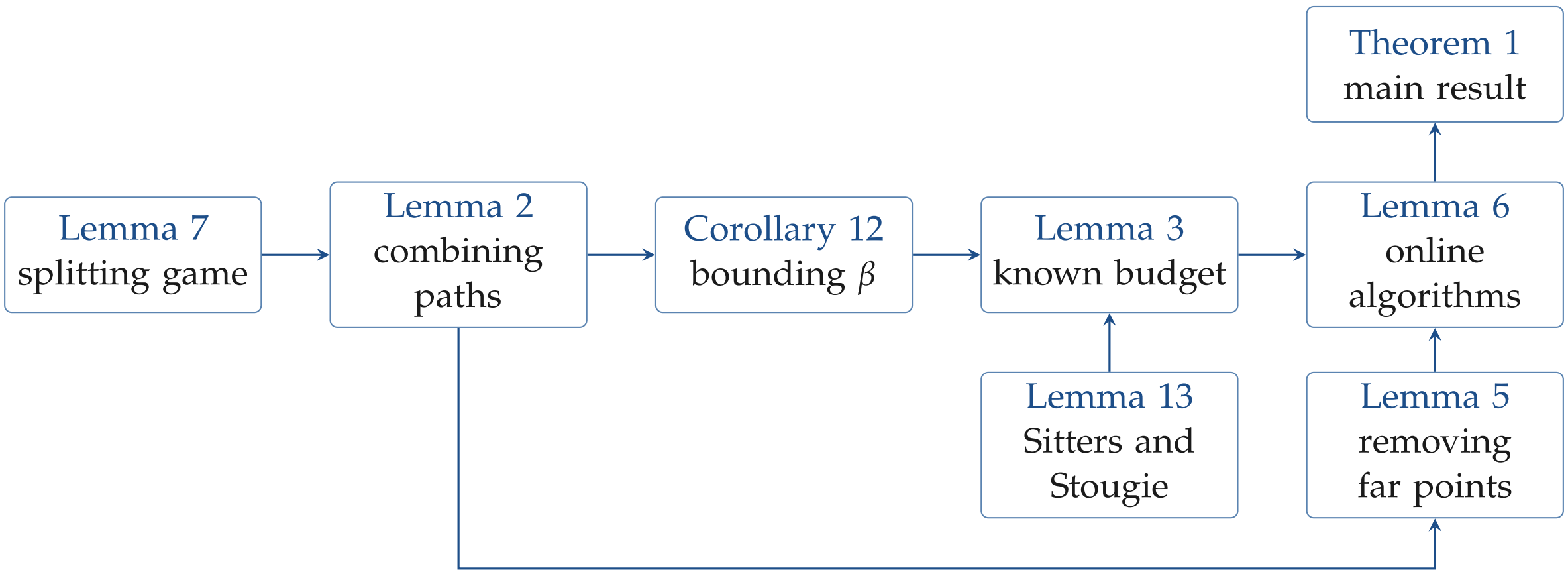
\begin{figure}[t]
\centering
\begin{tikzpicture}[font=\small,
    box/.style={draw=accentmuted,rounded corners=2pt,align=center,text width=2.35cm,inner sep=3pt,minimum height=1.15cm},
    use/.style={->,>=stealth,semithick,draw=accent}]
  \node[box] (game)    at (0,0)       {\cref{lem:game}\\splitting game};
  \node[box] (merging) at (3.25,0)    {\cref{lem:merging}\\combining paths};
  \node[box] (indep)   at (6.5,0)     {\cref{cor:independent}\\bounding $\beta$};
  \node[box] (budget)  at (9.75,0)    {\cref{lem:budget}\\known budget};
  \node[box] (levels)  at (13,0)      {\cref{lem:levels}\\online algorithms};
  \node[box] (restart) at (9.75,-1.9) {\cref{lem:restart}\\Sitters and Stougie};
  \node[box] (child)  at (13,-1.9)   {\cref{lem:child}\\removing far points};
  \node[box] (main)    at (13,1.9)    {\cref{thm:main}\\main result};
  \draw[use] (game) -- (merging);
  \draw[use] (merging) -- (indep);
  \draw[use] (indep) -- (budget);
  \draw[use] (budget) -- (levels);
  \draw[use] (restart) -- (budget);
  \draw[use] (child) -- (levels);
  \draw[use] (levels) -- (main);
  \draw[use] (merging.south) -- ++(0,-2.4) -| (child.south);
\end{tikzpicture}
\caption{The main statements of the paper. An arrow from one statement to another means that the former is used in the proof of the latter, either directly or via auxiliary statements that are not shown. The induction on~$k$ in the proof of \cref{lem:levels} is not shown.}
\label{fig:overview}
\end{figure}

The rest of the paper is organized as follows. In \cref{sec:prelim}, we state two results used by our algorithm: a lemma on combining paths, and a lemma that reduces the problem to the case where an upper bound on the cost is known. In \cref{sec:warmup}, we use them for $k=2$, where the proof is short and essentially due to Sitters and Stougie~\cite{SitSto06}. We present the algorithm for every $k$ in \cref{sec:online}, and we prove the two results in \cref{sec:reduction,sec:merging}. The dependencies between the main statements are shown in \cref{fig:overview}.

%%%%%%%%%%%%%%%%%%%%%%%%%%%%%%%%%%%%%%%%%%%%%%%%%%%%%%%%%%%%%%%%%%%%%%%%%%%%%%%%%%%%%%%%%%%

\section{Definitions and two tools}\label{sec:prelim}

For an integer $\ell \geq 0$, let $[\ell] \define \set{1,\dots,\ell}$. A \emph{configuration} is a tuple $x=(x_1,\dots,x_k)$ with $x_i \in M_i$, and the distance between two configurations is $d(x,y) \define \sum_{i=1}^k d_i(x_i,y_i)$.

\paragraph{Requests.}

A \emph{request}~$r$ names a nonempty set $I(r) \subseteq [k]$ of coordinates, and it names a point $r_i \in M_i$ for each $i \in I(r)$. We call $r_i$ the \emph{name} of coordinate~$i$ in~$r$. The request $r$ is served by a configuration $x$ if $x_i = r_i$ for some $i \in I(r)$. In this case, we say that $x$ serves $r$ \emph{in coordinate~$i$} or \emph{by server~$i$}. Generalized $k$-server is the case where $I(r) = [k]$ for each request. We allow arbitrary sets $I(r)$, as our algorithm removes names from requests. Such requests are also considered in~\cite{FagZha26}.

A \emph{segment} of a sequence of requests consists of consecutive requests of this sequence. Throughout the paper, each class of sequences that we consider is closed under taking segments.

\paragraph{Solutions.}

A \emph{path} for a sequence $\sigma$ of requests consists of a starting configuration, one configuration for each request, and a final configuration. Its cost is the sum of distances between consecutive configurations, and we denote the cost of a path $T$ by~$\abs{T}$. A path is a \emph{solution} for $\sigma$ if the configuration chosen for each request serves this request. We write $\OPT(O,\sigma)$ for the minimum cost of a solution that starts at configuration~$O$. When we want to emphasize that the starting configuration of a~solution is not prescribed, we call this solution \emph{free-start}.

For a set $J \subseteq [k]$, let $\beta_J(\sigma)$ be the minimum cost of a free-start solution for $\sigma$ in which each request is served by a server from~$J$. We set $\beta_J(\sigma) \define \infty$ if some request of $\sigma$ names no coordinate of~$J$. For $k \geq 2$, let $\beta(\sigma)$ be the minimum of $\beta_J(\sigma)$ over all sets $J$ of $k-1$ coordinates.

A function $G$ on sequences is \emph{superadditive} if $G(\sigma) \geq \sum_h G(\sigma_h)$ whenever $\sigma_1,\sigma_2,\dots$ are disjoint segments of~$\sigma$. Each function $\beta_J$ is nonnegative and superadditive, as a solution for $\sigma$ can be split into solutions for the segments. The same holds for~$\beta$. Such values and their superadditivity are also used for the weighted problem in~\cite{FagZha26}, and for $k=2$, the value $\beta(\sigma)$ appears in~\cite[Section~3]{SitSto06}.

\paragraph{Online algorithms.}

An online algorithm $A$ takes an initial configuration $O$ as a parameter, and $A(O,\sigma)$ denotes its cost on~$\sigma$. All algorithms in this paper are deterministic. We call $A$ \emph{strictly $R$-competitive} on a class of sequences if $A(O,\sigma) \leq R \cdot \OPT(O,\sigma)$ for every $O$ and every $\sigma$ in the class. The function $\OPT$ and all functions $\beta_J$ can be \emph{computed online}, i.e., we can compute their values for the requests seen so far. Indeed, it is sufficient to consider solutions whose servers use only the points named by the requests and, for $\OPT$, their initial positions.

\paragraph{Combining paths.}

In our proof, we have many paths that use the same set of servers, but each of them may fail to serve some requests. The following lemma shows that they can be combined into one solution if each request is served by almost all of them. For two weighted servers in a common metric space, such a result was proven in~\cite[Theorem~4.1]{FagZha26}. Our proof for the general case is different, and we present it in \cref{sec:merging}.

\begin{restatable}{lemma}{lemMerging}\label{lem:merging}
    For every $k \geq 1$ and $p \geq 1$, there are constants $n > p$ and $C \geq 1$ with the following property. Consider a sequence of requests for $k$ servers and $n$ paths for this sequence, where each request is served by all these paths except for at most~$p$ of them. Then, there is a free-start solution whose cost is at most $C$ times the total cost of these paths.
\end{restatable}

\paragraph{A known budget.}

The next lemma reduces the problem to finding a constant number of candidate algorithms, where one of them has to be cheap once we know an upper bound $B$ on the cost, called a \emph{budget}. It allows us to include $\beta(\sigma)$ in this bound, although $\beta(\sigma)$ does not appear in the resulting guarantee. For $G=0$, this is the scheme used by Faghfoor Maghrebi and Zhang~\cite{FagZha26} for the weighted problem: they guess the budget, choose among candidates, and remove the additional term using the theorem of Sitters and Stougie~\cite{SitSto06}. We extend it to arbitrary metric spaces and to the function~$G$. In our application, $G$ is the minimum cost of a family of paths with certain properties (see \cref{sec:online-idea}), and at the beginning, $G = 0$. We prove the lemma in \cref{sec:reduction}.

\begin{restatable}{lemma}{lemBudget}\label{lem:budget}
    Fix $k \geq 2$, a class $\gC$ of sequences of requests, a nonnegative superadditive function~$G$ with finite values on $\gC$ that can be computed online, a constant $a \geq 1$ and an integer $N \geq 1$. Assume that for every configuration $O$ and every $B>0$, there are $N$ online algorithms that start at~$O$, called \emph{candidates}, where each of them may declare a permanent failure at some request and stop, with the following property: for every $\sigma \in \gC$ with $\OPT(O,\sigma) + G(\sigma) + \beta(\sigma) \leq B$, at least one candidate does not fail on $\sigma$ and its cost on $\sigma$ is at most $a \cdot B$. Then, there is an online algorithm whose cost is at most $R \cdot (\OPT(O,\sigma) + G(\sigma))$ for every $O$ and every $\sigma \in \gC$, where $R$ depends only on $k$, $a$ and~$N$.
\end{restatable}

%%%%%%%%%%%%%%%%%%%%%%%%%%%%%%%%%%%%%%%%%%%%%%%%%%%%%%%%%%%%%%%%%%%%%%%%%%%%%%%%%%%%%%%%%%%

\section{Warm-up: two servers}\label{sec:warmup}

In this section, we prove \cref{thm:main} for $k=2$. This case was solved by Sitters and Stougie~\cite{SitSto06}, and the following proof is essentially theirs (see \cite[Section~3]{SitSto06}), stated in terms of our two tools. Most of their work is contained in \cref{lem:restart}, which we use in the proof of \cref{lem:budget}. We present this proof, as it shows both parts of our general proof in their simplest form. For $k=2$, the proof of \cref{lem:budget} uses \cref{lem:merging} only for one server, and thus we start with this case.

\begin{proof}[Proof of \cref{lem:merging} for one server]
    We show that the lemma holds with $n = 2p+1$ and $C=1$. Consider two consecutive requests. Each of them is served by all paths except for at most~$p$ of them, and hence, as $n > 2p$, some path serves both. The distance between the two requested points is at most the movement of this path between these requests. Consider the solution that starts at the first requested point and serves all requests. By summing over all pairs of consecutive requests, we obtain that its cost is at most the total cost of the paths.
\end{proof}

\begin{proof}[Proof of \cref{thm:main} for $k=2$]
    We apply \cref{lem:budget} to the function $G=0$ and to the class of all sequences whose requests name points in both spaces. Fix $O$ and $B>0$. We use two candidates that never fail: for $i \in \set{1,2}$, the $i$-th candidate serves all requests by server~$i$. Let $c_i$ be its cost on a sequence $\sigma = r^1,\dots,r^\ell$. We show that
    \[
        \min\set{c_1,c_2} \leq \OPT(O,\sigma) + 2 \cdot \beta(\sigma) .
    \]
    Note that $\beta(\sigma)$ is the minimum of $\beta_{\set{1}}(\sigma)$ and $\beta_{\set{2}}(\sigma)$, where $\beta_{\set{i}}(\sigma)$ is the cost of a single server~$i$ that starts at $r^1_i$ and serves all requests.
    By symmetry, we may assume that $\beta(\sigma) = \beta_{\set{2}}(\sigma)$. Fix an optimal solution that starts at~$O$. If it serves all requests by server~$1$, then $c_1 \leq \OPT(O,\sigma)$. Otherwise, it serves some request $r^t$ by server~$2$, and hence $d_2(O_2,r^t_2) \leq \OPT(O,\sigma)$. As $d_2(r^t_2,r^1_2) \leq \beta(\sigma)$, we have $d_2(O_2,r^1_2) \leq \OPT(O,\sigma) + \beta(\sigma)$, and thus $c_2 \leq \OPT(O,\sigma) + 2 \cdot \beta(\sigma)$.

    Therefore, if $\OPT(O,\sigma) + \beta(\sigma) \leq B$, then one of the candidates has cost at most $2B$. By \cref{lem:budget}, there is an online algorithm whose cost is at most $R \cdot \OPT(O,\sigma)$ for every $O$ and every~$\sigma$, where $R$ is a constant.
\end{proof}

For $k \geq 3$, both parts are more difficult, for the reasons described in \cref{sec:intro}: a path may serve consecutive requests by different servers, and it is possible that no fixed set of $k-1$ servers is sufficient.

%%%%%%%%%%%%%%%%%%%%%%%%%%%%%%%%%%%%%%%%%%%%%%%%%%%%%%%%%%%%%%%%%%%%%%%%%%%%%%%%%%%%%%%%%%%

\section{The online algorithm\texorpdfstring{: proof of \cref{thm:main}}{}}\label{sec:online}

In this section, we prove \cref{thm:main} in a stronger form: we allow requests that name an arbitrary nonempty set of coordinates. The proof uses \cref{lem:merging,lem:budget}, whose proofs in \cref{sec:reduction,sec:merging} do not depend on this section. We use induction on~$k$. For $k=1$, there is only one way to serve the requests, and thus $f(1)=1$. In the rest of this section, we fix $k \geq 2$ and assume that the theorem holds in this stronger form for $k-1$ servers. We call a value a \emph{constant} if it depends only on~$k$.

\subsection{Proof idea}\label{sec:online-idea}

By \cref{lem:budget} applied to $G=0$, we may assume that we know a value $B \geq \OPT + \beta$, and it is sufficient that one of a constant number of candidates has cost $O(B)$. An optimal solution never moves a server farther than $B$ from its initial position. Hence, we may remove from each request the points at distance more than $B$ from the initial positions of the servers; we call the resulting requests \emph{reduced}. Let $F$ be a free-start solution of cost $\beta$ that uses $k-1$ servers only. If $F$ also serves the reduced requests, then its servers are close to their initial positions. Thus, by the inductive assumption, we can serve all requests by these $k-1$ servers at cost $O(B)$. This part of the argument follows the approach of Faghfoor Maghrebi and Zhang~\cite[Sections~3.1 and~6]{FagZha26} for the weighted problem. The treatment of the remaining case, described below, is new.

The hard case is when $F$ uses some of the removed points. As described in \cref{sec:intro}, we then allow $F$ to skip the requests that lost a point. (In the informal explanations in \cref{sec:online}, we use the word \emph{solution} also for paths that may skip some requests.) We apply \cref{lem:budget} again, now with $G$ equal to the cost of the remaining part of~$F$. This cost is at most~$B$, and hence it is sufficient to be competitive against $\OPT+G$. The lemma allows us to include in the bound $B$ also the cost of the best free-start solution that uses $k-1$ servers and serves the reduced requests, and we repeat the whole argument. These applications of the lemma are nested: a candidate in one of them is an algorithm obtained from the next one, which guesses its own value of~$B$. In this way, we obtain further solutions that use at most $k-1$ servers and may skip requests.

To combine these solutions using \cref{lem:merging}, we need that each request is skipped by at most $k-1$ of them. We ensure that a request that lost $j$ points is skipped by at most $j$ solutions. To this end, whenever we remove points, we allow only one solution to skip further requests: if several solutions use the removed points, then we keep only one of them. We choose the threshold for the distance among several multiples of~$B$, so that each server of each solution serves requests either only at removed points or only at the remaining ones. Hence, the solution that we keep stops using at least one of its servers. We measure the progress by assigning weights to the solutions: the fewer servers a solution uses, the larger its weight. Among the solutions that use the removed points, we keep the one of the largest weight. The weights are chosen so that it gains at least as much weight as we lose by dropping the other ones. As we also add a new solution in each repetition, the total weight of our solutions increases each time. As the weight of a single solution is bounded, after a constant number of repetitions, we have sufficiently many solutions to combine them. The algorithm does not have to know these solutions: in the proof, $G$ is the minimum cost of a family of solutions with the required properties.

\subsection{Families of paths}\label{sec:families}

In a \emph{family} of paths for a sequence~$\sigma$, each path has a set $J \subsetneq [k]$ of \emph{permitted} servers. A family is finite, and it may contain the same path several times. A~path with a set $J$ \emph{misses} (or skips) a request~$r$ if it does not serve $r$ by a server from~$J$. In particular, a path with $J = \emptyset$ misses all requests. A family is \emph{admissible} if each request~$r$ is missed by at most $k-\abs{I(r)}$ of its paths. The \emph{cost} of a family is the total cost of its paths.

Let $q$ and $C'$ be the constants $n$ and $C$ of \cref{lem:merging} for $k-1$ servers and $p=k-1$, and let $M \define k \cdot (q-1)+1$.

\begin{lemma}\label{lem:terminal}
    If a sequence $\sigma$ has an admissible family of $M$ paths of cost~$D$, then $\beta(\sigma) \leq C' \cdot D$.
\end{lemma}

\begin{proof}
    For each path of the family, we choose one coordinate that does not belong to its set of permitted servers. As $M > k \cdot (q-1)$, the same coordinate~$i$ is chosen for some $q$ paths. Let $K \define [k] \setminus \set{i}$. The permitted servers of these $q$ paths belong to~$K$. Hence, each request $r$ is served by servers from~$K$ in all these paths except for at most $k-\abs{I(r)} \leq k-1$ of them. As $q > k-1$, each request names a coordinate of~$K$. Therefore, we may restrict all requests and paths to the coordinates of~$K$, and by \cref{lem:merging} applied to $k-1$ servers and $p=k-1$, we obtain that $\beta_K(\sigma) \leq C' \cdot D$.
\end{proof}

We define the \emph{weight} of a path with a set $J$ of permitted servers as $M^{k-1-\abs{J}}$. The weight of a family is the total weight of its paths. As the weight of a path is at most $M^{k-1}$, the weight of a family of fewer than $M$ paths is at most $T \define (M-1) \cdot M^{k-1}$.

For each integer $t$ with $0 \leq t \leq T$, let $G_t(\sigma)$ be the minimum cost of an admissible family for $\sigma$ that has fewer than $M$ paths and weight at least~$t$. Informally, $G_t$ is the cost of the solutions collected so far, and $t$ is a lower bound on their total weight. We set $G_t(\sigma) \define \infty$ if there is no such family. Let $\gC_t$ be the class of all sequences $\sigma$ with $G_t(\sigma) < \infty$. The empty family shows that $G_0 = 0$ and that $\gC_0$ contains all sequences.

To apply \cref{lem:budget} to~$G_t$, we verify its assumptions. The function $G_t$ is nonnegative. It is superadditive, as a family for $\sigma$ can be restricted to each of several disjoint segments of~$\sigma$. The sets of permitted servers do not change, and thus the restricted families are admissible and have the same weight, and their total cost is at most the cost of the original family. In particular, $\gC_t$ is closed under taking segments.

Finally, $G_t$ can be computed online. Indeed, we may fix the sets of permitted servers of all paths and, for each path, the set of requests that it is allowed to miss. There are finitely many such choices for the requests seen so far. If a path with a set~$J$ has to serve a subsequence $\sigma'$ of~$\sigma$, then its minimum cost is $\beta_J(\sigma')$, as its servers do not have to move at the remaining requests. (Note that $\beta_{\emptyset}(\sigma')$ is $0$ if $\sigma'$ is empty and $\infty$ otherwise.)

\subsection{Removing far points}\label{sec:child}

Let $L \define (k-1) \cdot M+1$. Fix a configuration $O$ and $B > 0$. For a sequence $\sigma$ and $s \in [L]$, let $\sigma^s$ be obtained from $\sigma$ by removing from each request~$r$ the names of all coordinates $i \in I(r)$ with $d_i(O_i,r_i) > s \cdot B$. We call these points~$r_i$ \emph{removed}. If some request loses all its names, then we say that $\sigma^s$ is undefined. Each solution for $\sigma^s$ is also a solution for~$\sigma$.

\begin{lemma}\label{lem:child}
    Let $0 \leq t < T$ be an integer, and let $\sigma$ be a sequence with
    \begin{equation}\label{eq:budget}
        \OPT(O,\sigma) + G_t(\sigma) + \beta(\sigma) \leq B .
    \end{equation}
    Then, for each $s \in [L]$, the sequence $\sigma^s$ is defined and $\OPT(O,\sigma^s) \leq \OPT(O,\sigma)$. Furthermore, there is $s \in [L]$ such that $G_{t+1}(\sigma^s) \leq B$ or $\beta(\sigma^s) \leq C' \cdot B$.
\end{lemma}

\begin{proof}
    Each server of an optimal solution for $\sigma$ that starts at~$O$ is always at distance at most $B \leq s \cdot B$ from its initial position. Hence, no request loses all its names, and this solution also serves~$\sigma^s$.

    We take a family of cost $G_t(\sigma)$ from the definition of~$G_t$, and we add to it a free-start solution of cost $\beta(\sigma)$ in which all requests are served by servers from a set of $k-1$ coordinates. This set is its set of permitted servers. This solution misses no request, and its weight is~$1$. Hence, the resulting family is admissible, it has at most $M$ paths, its weight is at least $t+1$, and its cost is at most~$B$.

    For each path of this family and each request that it does not miss, we fix one permitted server that serves this request, and we say that the request is \emph{assigned} to this server. Consider a path and one of its permitted servers~$i$. The distances $d_i(O_i,r_i)$ for the requests $r$ assigned to this server differ by at most its movement, i.e., by at most~$B$. Hence, for at most one $s \in [L]$, some of these distances are at most $s \cdot B$ and some are greater than $s \cdot B$. As there are at most $M \cdot (k-1) < L$ pairs of a path and its permitted server, we can choose $s \in [L]$ for which this happens for no pair. Thus, for this~$s$, each permitted server of each path serves the requests assigned to it either only at removed points or only at the remaining ones.

    We call a path \emph{affected} if at least one of its permitted servers serves some request assigned to it at a removed point. The paths that are not affected miss the same requests in $\sigma^s$ as in~$\sigma$. If there are affected paths, then we keep one of them that has the largest weight~$w$, and we drop the other ones. From the set of permitted servers of the path that we keep, we remove all servers that serve some request assigned to them at a removed point. As we remove at least one server, the weight of this path becomes at least $M \cdot w$. This is at least the total weight of all affected paths before this change, as there are at most $M$ of them. Therefore, the weight of the family is still at least $t+1$.

    We show that the new family is admissible for~$\sigma^s$. Only the affected path that we kept may miss a request of $\sigma^s$ whose counterpart in $\sigma$ it did not miss. This happens only if this request was assigned to a server that is no longer permitted, and then it was served at a removed point. Hence, this request lost at least one name, and the number of paths that are allowed to miss it increased by at least~$1$.

    The cost of the new family is at most~$B$. If it has fewer than $M$ paths, then $G_{t+1}(\sigma^s) \leq B$. Otherwise, it has $M$ paths, and $\beta(\sigma^s) \leq C' \cdot B$ by \cref{lem:terminal}.
\end{proof}

\subsection{The candidates}\label{sec:levels}

We now apply \cref{lem:budget} to the functions~$G_t$. In \cref{sec:online-idea}, we started with $G=0$ and increased the weight. The formal proof goes in the opposite direction, as the algorithm for $t$ uses the algorithm for $t+1$ as a candidate.

\begin{lemma}\label{lem:levels}
    For each integer $t$ with $0 \leq t \leq T$, there are a constant $R_t$ and an online algorithm whose cost is at most $R_t \cdot (\OPT(O,\sigma) + G_t(\sigma))$ for every $O$ and every $\sigma \in \gC_t$.
\end{lemma}

\begin{proof}
    We use downward induction on~$t$. Let $t=T$. A family of fewer than $M$ paths has weight $T$ only if it consists of $M-1$ paths without permitted servers. These paths miss all requests. As $q \geq 2$, their number is $M-1 = k \cdot (q-1) \geq k$, while an admissible family has at most $k-1$ paths that miss a given request. Hence, $\gC_T$ contains only the empty sequence, and the lemma holds with $R_T=1$.

    Let $t<T$. We apply \cref{lem:budget} to the class $\gC_t$ and the function~$G_t$. Fix $O$ and $B>0$. For each $s \in [L]$, we define $k+1$ candidates. Each of them creates the sequence $\sigma^s$ online and serves it as described below. As $\sigma^s$ is obtained by removing names, the candidate serves $\sigma$ as well. The candidate declares a failure once some request loses all its names.
    \begin{itemize}
        \item One candidate is the algorithm that exists for $t+1$ by the inductive assumption, started at~$O$. It also declares a failure once $\sigma^s$ does not belong to~$\gC_{t+1}$.
        \item For each set $K$ of $k-1$ coordinates, one candidate uses only the servers from~$K$, and it runs the strictly $f(k-1)$-competitive algorithm for them on the requests restricted to~$K$, started at their positions in~$O$. It also declares a failure once some request of $\sigma^s$ names no coordinate of~$K$.
    \end{itemize}

    We show that, for every $\sigma \in \gC_t$ that satisfies~\eqref{eq:budget}, some candidate does not fail and its cost is at most a constant times~$B$. We take $s$ from \cref{lem:child}. No request loses all its names, and $\OPT(O,\sigma^s) \leq \OPT(O,\sigma) \leq B$.

    If $G_{t+1}(\sigma^s) \leq B$, then $\sigma^s \in \gC_{t+1}$, and as this class is closed under taking segments, the candidate for $t+1$ does not fail. Its cost is at most $R_{t+1} \cdot (\OPT(O,\sigma^s) + G_{t+1}(\sigma^s)) \leq 2 R_{t+1} \cdot B$.

    Otherwise, $\beta(\sigma^s) \leq C' \cdot B$, i.e., for some set $K$ of $k-1$ coordinates, there is a free-start solution for $\sigma^s$ that uses only servers from~$K$ and costs at most $C' \cdot B$. In particular, the candidate for~$K$ does not fail. As in~\cite[Section~3.1]{FagZha26}, we bound the cost of moving the servers from $O$ to the start of this solution. We may assume that each of its servers starts at the first point where it serves a request, or does not move at all if there is no such point. These points are named by requests of~$\sigma^s$, and hence they are at distance at most $L \cdot B$ from the initial positions of the servers in~$O$. Therefore, the servers from $K$ can start at $O$ and serve $\sigma^s$ at cost at most $((k-1) \cdot L + C') \cdot B$, and the cost of the candidate is at most $f(k-1)$ times this bound.

    The number of candidates is $(k+1) \cdot L$, which is a constant, and hence the lemma follows by \cref{lem:budget}.
\end{proof}

\begin{proof}[Proof of \cref{thm:main}]
    As $G_0 = 0$ and $\gC_0$ contains all sequences of requests, the theorem holds for $k$ servers with $f(k) \define R_0$ by \cref{lem:levels}.
\end{proof}

%%%%%%%%%%%%%%%%%%%%%%%%%%%%%%%%%%%%%%%%%%%%%%%%%%%%%%%%%%%%%%%%%%%%%%%%%%%%%%%%%%%%%%%%%%%

\section{Combining paths into one solution\texorpdfstring{: proof of \cref{lem:merging}}{}}\label{sec:merging}

In this section, we prove \cref{lem:merging}, which we restate below. In the other proofs, we apply it to $k-1$ servers, but here, $k$ is the number of servers in the lemma.

\lemMerging*

\subsection{The splitting game}\label{sec:game}

We reduce \cref{lem:merging} to a game on a finite set $N$, played by an adversary and a solver. The solver holds sets $S_1,\dots,S_k$, initially all equal to~$N$. In each step, the adversary chooses $i$ and splits $S_i$ into two nonempty parts. The solver keeps one of them as the new set~$S_i$, and the other one is called a \emph{discard} of coordinate~$i$.

In our application, the elements of $N$ are the given paths, and server~$i$ of the constructed solution is always at the position of the $i$-th server of some path from~$S_i$. We consider an interval of requests, and we allow a split of $S_i$ only if no two paths from different parts have their $i$-th servers at the same point at any of these requests. Therefore, all paths from $S_i$ that serve a given request in coordinate~$i$ belong to the same part. Hence, if no path from $S_i$ serves this request in coordinate~$i$, then all paths that serve it there belong to one discard, and the solver has to ensure that no $k$ discards contain almost all paths. If no split is allowed, then the paths from $S_i$ are connected by points where the $i$-th servers of two paths meet, and we can bound the cost of switching between the paths by their movement.

\begin{lemma}\label{lem:game}
    For every $k \geq 1$ and $m \geq 1$, there is a constant $\delta(k,m) \in (0,1]$ such that, for every finite set $N$ with a probability measure~$\mu$, the solver has a strategy that guarantees the following property at each time: for every choice of at most $m$ discards, the set of elements that belong to none of them has measure at least $\delta(k,m)$.
\end{lemma}

In the proof of \cref{lem:merging}, we use the lemma only for $m=k$ and the uniform measure, but its general form is needed for the induction in its proof. We first show how it implies \cref{lem:merging}, and we prove it in \cref{sec:game-proof}.

\subsection{From the game to one solution\texorpdfstring{: proof of \cref{lem:merging}}{}}\label{sec:merging-proof}

The proof consists of three steps. First, we show that, as long as all splits made so far were allowed, the sets $S_i$ contain paths whose servers can serve each request (\cref{lem:serving}). Next, we show that if no split is allowed on an interval of requests, then the cost of switching between the paths from the sets $S_i$ is at most the movement of all paths in this interval (\cref{lem:joining}). Finally, we partition the sequence into single requests and intervals on which a split is allowed, make such a split in each of these intervals separately, and use induction.

Fix an integer $n > p/\delta(k,k)$, where $\delta$ is the function of \cref{lem:game}. As $\delta(k,k) \leq 1$, we have $n > p$. Consider a sequence of requests and $n$ paths as in \cref{lem:merging}. We play the game on the set $N$ of these $n$ paths, where identical paths are treated as different elements, and the solver uses the strategy of \cref{lem:game} for $m=k$ and the uniform measure. By the choice of~$n$, for every choice of at most $k$ discards, more than $p$ paths belong to none of them.

We number the requests by times $1,2,\dots$. The position of a server of a path at time~$t$ is its position in the configuration chosen for the $t$-th request. Let $V$ be a nonempty interval of times. A split of $S_i$ is \emph{allowed} on $V$ if, at each time of~$V$, no two paths from different parts have their $i$-th servers at the same point. A~state of the game consists of the current sets $S_1,\dots,S_k$ and of the sequence of all previous splits and discards. We consider only states that can be reached when the solver uses the strategy fixed above. A state is \emph{valid} on $V$ if all previous splits were allowed on~$V$. In this case, it is also valid on every subinterval of~$V$.

For a given state of the game, a configuration $x$ is \emph{available} at time~$t$ if, for each~$i$, some path from $S_i$ has its $i$-th server at $x_i$ at time~$t$. These paths may be different for different coordinates. Let $\Lambda(V)$ be the total movement of all paths between the first and the last time of~$V$.

\needspace{7\baselineskip}
\begin{lemma}\label{lem:serving}
    If a state is valid on~$V$, then at each time of~$V$, some available configuration serves the request.
\end{lemma}

\begin{proof}
    Fix a time $t$ of~$V$, and let $X_i$ be the set of paths that serve the request in coordinate~$i$. At time~$t$, their $i$-th servers are at the same point, and thus no split allowed on $V$ divides~$X_i$. Hence, if $X_i$ is nonempty, then it is contained either in $S_i$ or in a single discard of coordinate~$i$. In the former case, each available configuration that uses a path from $X_i$ in coordinate~$i$ serves the request, and there is such a configuration, as all sets $S_j$ are nonempty. If the former case does not hold for any~$i$, then at most $k$ discards contain all paths that serve the request, i.e., all paths except for at most~$p$. This contradicts the choice of~$n$.
\end{proof}

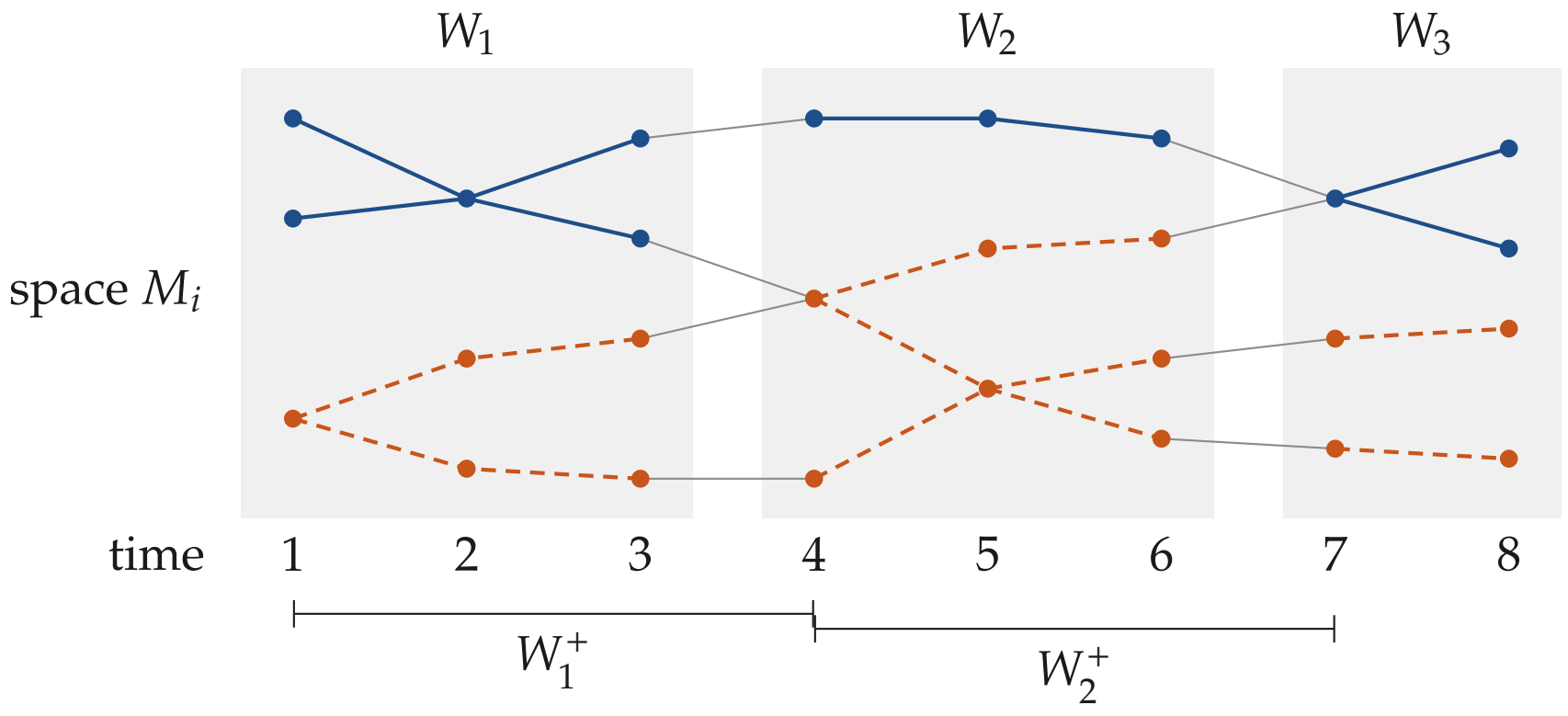
\begin{figure}[t]
\centering
\begin{tikzpicture}[x=1.25cm,y=0.72cm,font=\small]
  % intervals W_h
  \foreach \h/\a/\b in {1/1/3, 2/4/6, 3/7/8} {
    \fill[black!6] (\a-0.3,0) rectangle (\b+0.3,4.5);
    \node at ({(\a+\b)/2},4.85) {$W_{\h}$};
  }
  % movement between the intervals
  \foreach \x/\p/\q in {3/3.8/4, 3/2.8/2.2, 3/1.8/2.2, 3/0.4/0.4, 6/3.8/3.2, 6/2.8/3.2, 6/1.6/1.8, 6/0.8/0.7}
    \draw[black!45] (\x,\p) -- (\x+1,\q);
  % paths, colored by the parts of the split allowed on W_h
  \begin{scope}[figA,thick,every node/.style={circle,fill,inner sep=1.3pt}]
    \draw (1,4) node {} -- (2,3.2) node {} -- (3,3.8) node {};
    \draw (1,3) node {} -- (2,3.2) -- (3,2.8) node {};
    \draw (4,4) node {} -- (5,4) node {} -- (6,3.8) node {};
    \draw (7,3.2) node {} -- (8,3.7) node {};
    \draw (7,3.2) -- (8,2.7) node {};
  \end{scope}
  \begin{scope}[figB,thick,densely dashed,every node/.style={circle,fill,solid,inner sep=1.3pt}]
    \draw (1,1) node {} -- (2,1.6) node {} -- (3,1.8) node {};
    \draw (1,1) -- (2,0.5) node {} -- (3,0.4) node {};
    \draw (4,2.2) node {} -- (5,2.7) node {} -- (6,2.8) node {};
    \draw (4,2.2) -- (5,1.3) node {} -- (6,1.6) node {};
    \draw (4,0.4) node {} -- (5,1.3) -- (6,0.8) node {};
    \draw (7,1.8) node {} -- (8,1.9) node {};
    \draw (7,0.7) node {} -- (8,0.6) node {};
  \end{scope}
  % times and intervals W_h^+
  \foreach \t in {1,...,8} \node at (\t,-0.35) {$\t$};
  \node[left] at (0.6,-0.35) {time};
  \node[left] at (0.6,2.25) {space $M_i$};
  \draw[|-|] (1,-0.95) -- node[below] {$W_1^+$} (4,-0.95);
  \draw[|-|] (4,-1.1) -- node[below] {$W_2^+$} (7,-1.1);
\end{tikzpicture}
\caption{The intervals in the proof of \cref{lem:merging}, for a set $S_i$ of four paths, where all other sets $S_j$ contain only one path. The lines show the positions of the $i$-th servers of the paths from~$S_i$. In each interval~$W_h$, the solid and the dashed paths are never at the same point, and hence the split into these two parts is allowed on~$W_h$. In~$W_1$, the paths of each part are connected by common points, and two paths from different parts meet at time~$4$. Hence, no split is allowed on~$W_1^+$, and similarly for $W_2^+$ and time~$7$.}
\label{fig:intervals}
\end{figure}

\begin{lemma}\label{lem:joining}
    Consider a state in which no split is allowed on~$V$. Let $x$ and $y$ be configurations available at times $s$ and $t$ of~$V$, respectively. Then, $d(x,y) \leq \Lambda(V)$.
\end{lemma}

\begin{proof}
    Fix a coordinate~$i$. Consider the graph whose vertices are all pairs of a path from $S_i$ and a time of~$V$. We connect the pairs of the same path and consecutive times by an edge whose length is the movement of the $i$-th server of this path between these times. We connect two pairs with the same time by an edge of length~$0$ if the $i$-th servers of their paths are at the same point at this time. This graph is connected: otherwise, as all pairs of the same path are in one connected component, we could split $S_i$ into the paths of one component and the remaining ones, and this split would be allowed on~$V$. By the triangle inequality along a simple path in this graph, $d_i(x_i,y_i)$ is at most the total length of all edges, i.e., at most the total movement of the $i$-th servers of all paths within~$V$. The lemma follows by summing over all coordinates.
\end{proof}

\begin{proof}[Proof of \cref{lem:merging}]
    For a state of the game, let $\Phi \define \sum_{i=1}^k (\abs{S_i}-1)$. We show by induction on~$\Phi$ that, for every nonempty interval $V$ and every state valid on~$V$, we can choose, for each time of~$V$, a configuration available at this time, such that these configurations serve all requests of $V$ and the total distance between consecutive ones is at most $(\Phi+1) \cdot \Lambda(V)$.

    If $\Phi=0$, then each set $S_i$ contains only one path, and there is only one available configuration at each time. By \cref{lem:serving}, it serves the request. In each coordinate, we follow a single path, and thus the cost is at most~$\Lambda(V)$.

    Let $\Phi \geq 1$. We partition $V$ into intervals $W_1,W_2,\dots$ greedily: $W_h$ is the longest interval contained in~$V$ that starts right after $W_{h-1}$ (at the first time of~$V$ for $h=1$) and that either consists of a single time or has a split that is allowed on~$W_h$ in the given state (cf.~\cref{fig:intervals}). If $W_h$ consists of a single time, then we use the configuration given by \cref{lem:serving}. Otherwise, the adversary makes a split allowed on~$W_h$, and the solver responds. We do this for each such interval separately, always starting from the given state. The new state is valid on~$W_h$, and its value of $\Phi$ is smaller by at least~$1$. By the inductive assumption, we can serve the requests of $W_h$ at cost at most $\Phi \cdot \Lambda(W_h)$, using configurations that are available in the new state, and hence also in the given one. The total cost within all intervals $W_h$ is at most $\Phi \cdot \Lambda(V)$.

    It remains to bound the cost of moving between these intervals. For an interval $W_h$ that is not the last one, let $W_h^+$ be $W_h$ together with the next time. By the choice of~$W_h$, no split is allowed on $W_h^+$ in the given state. By \cref{lem:joining}, the distance between the configurations chosen at the last time of $W_h$ and at the next time is at most $\Lambda(W_h^+)$. Only consecutive intervals $W_h^+$ intersect, and they have only one time in common. Therefore, the sum of these distances is at most $\Lambda(V)$, which concludes the proof of the inductive step.

    If the sequence of requests is empty, then the lemma is trivial. Otherwise, we apply this statement to the interval of all times and to the initial state, where all sets $S_i$ contain all $n$ paths, and thus $\Phi = k \cdot (n-1)$. The chosen configurations form a free-start solution that starts at the first of them and ends at the last one, and hence the lemma holds with $C = k \cdot (n-1)+1$.
\end{proof}

\subsection{The strategy of the solver\texorpdfstring{: proof of \cref{lem:game}}{}}\label{sec:game-proof}

\begin{proof}[Proof of \cref{lem:game}]
    Fix $m \geq 1$. We use induction on~$k$. To simplify the notation, we set $\delta(0,m) \define 1$, which corresponds to the game without coordinates, where there are no discards. Fix $k \geq 1$, and assume that the lemma holds for all $j$ with $1 \leq j<k$.

    \paragraph{Idea.}

    Let $U$ be the set of elements that belong to all sets~$S_i$. No discard contains an element of~$U$. Each element has a weight, which is initially its measure~$\mu$; in the proof, the weights are given by a measure~$\lambda$. In the first phase, the solver always keeps at least half of the weight of~$U$. Whenever $U$ loses some weight, we increase the weights of its remaining elements, so that the weight of $U$ is again equal to~$1$. The phase ends once, for some set $J \subsetneq [k]$, the elements that belong to $S_i$ for all $i \in J$ have a large total weight. Before that, the total weight of all elements is bounded by a constant. Hence, the weights have increased by at most a constant factor, and the measure $\mu$ of~$U$ is still at least a constant. Once the phase ends, the weights do not change anymore, and the solver considers only these elements and uses the inductive strategy for the coordinates of~$J$. We show that each discard of a coordinate $i \notin J$ contains only a small part of the considered elements. Indeed, right before this discard, these elements belonged also to~$S_i$, and their weights did not increase afterwards. If they had a large weight, then the phase would have ended earlier, for the set $J \cup \set{i}$. (If $J \cup \set{i} = [k]$, then they belonged to~$U$, whose weight is only~$1$.)

    \paragraph{First phase.}

    For $J \subseteq [k]$, let $A_J$ be the set of elements that belong to $S_i$ for all $i \in J$. In particular, $A_{\emptyset} = N$ and $A_{[k]} = U$. During the game, these sets can only become smaller. Let $h_k \define 1$, and for $j=k-1,\dots,0$, let
    \begin{equation}\label{eq:constants}
        h_j \define \frac{2m \cdot (h_{j+1}+1)}{\delta(j,m)} .
    \end{equation}

    We use a measure $\lambda$ on~$N$, which changes during the first phase. At the beginning, $\lambda = \mu$. The first phase lasts as long as $\lambda(A_J) < h_{\abs{J}}$ for each $J \subsetneq [k]$. This holds at the beginning, as $h_j > 1$ for each $j<k$. In each step of the first phase, the solver keeps a part that contains at least half of the measure $\lambda$ of~$U$. Let $x$ be the measure of the elements that $U$ loses in this step. We multiply the measure of each remaining element of $U$ by $1/(1-x)$, and we do not change the measure of the other elements. Hence, $\lambda(U) = 1$ and $0 \leq x \leq 1/2$ in each step. The measure of $U$ after the step is increased from $1-x$ to~$1$, and thus, for each~$J$, the value of $\lambda(A_J)$ increases by at most~$x$, and $\lambda(N)$ increases by exactly~$x$.

    Before each step of the first phase, $\lambda(N) < h_0$, and the step increases $\lambda(N)$ by $x \leq 1/2$. As $\lambda(N) = 1$ at the beginning, the sum of the values $x$ over all steps of the first phase is at most~$h_0$. As $1/(1-x) \leq e^{2x}$ for $0 \leq x \leq 1/2$, the measure of each element has been multiplied by at most $e^{2h_0}$ in total, i.e.,
    \begin{equation}\label{eq:measures}
        \lambda(X) \leq e^{2h_0} \cdot \mu(X) \quad \text{for each } X \subseteq N .
    \end{equation}
    In particular, $\mu(U) \geq e^{-2h_0} \cdot \lambda(U) = e^{-2h_0}$ throughout the first phase. As no discard contains an element of~$U$, the lemma holds in this phase for each $\delta(k,m) \leq e^{-2h_0}$.

    \paragraph{Second phase.}

    Assume that the first phase ends. We fix a set $J \subsetneq [k]$ with $\lambda(A_J) \geq h_j$, where $j \define \abs{J}$, and we denote the set $A_J$ at this time by~$Q$. From now on, neither $\lambda$ nor $Q$ changes. As $Q \subseteq S_i$ for each $i \in J$, the solver may use the strategy for $j$ coordinates on the set $Q$ with the measure $\lambda$ scaled to a probability measure on~$Q$, for the coordinates of~$J$. In this game, the current sets are $S_i \cap Q$ for $i \in J$. If the adversary splits a set $S_i$ with $i \in J$ and one of the parts contains no element of~$Q$, then the solver keeps the other part, and the strategy ignores this step. In the remaining coordinates, the solver keeps an arbitrary part.

    \begin{claim}\label{clm:discard}
        Each discard $D$ of a coordinate $i \notin J$ satisfies $\lambda(D \cap Q) \leq h_{j+1}+1$.
    \end{claim}

    \begin{claimproof}
    Let $J' \define J \cup \set{i}$. Assume first that $D$ was made in the first phase. All elements of $D \cap Q$ belonged to $A_{J'}$ right before the step in which $D$ was made. At that time, $\lambda(A_{J'}) \leq h_{j+1}$. Indeed, if $J' \neq [k]$, then this holds as the first phase had not ended, and if $J' = [k]$, then $\lambda(A_{J'}) = \lambda(U) = 1 = h_k$. In this step and later, the elements of $D$ do not belong to~$U$, and hence their measure does not increase.

    Assume now that $D$ was made in the second phase. Then, all elements of $D \cap Q$ belonged to $A_{J'}$ at the end of the first phase. As above, $\lambda(A_{J'}) \leq h_{j+1}$ right before the last step of the first phase, and this step increased it by at most~$1/2$.
    \end{claimproof}

    Consider at most $m$ discards. The discards of the coordinates of $J$ that were made in the first phase or in the steps ignored by the strategy contain no elements of~$Q$. By the choice of the strategy, the elements of $Q$ that belong to none of the considered discards of the coordinates of~$J$ have measure $\lambda$ at least $\delta(j,m) \cdot \lambda(Q)$. By \cref{clm:discard} and \eqref{eq:constants}, the remaining considered discards contain elements of $Q$ of measure $\lambda$ at most $m \cdot (h_{j+1}+1) = \delta(j,m) \cdot h_j/2 \leq \delta(j,m) \cdot \lambda(Q)/2$. Hence, the elements of $Q$ that belong to none of the considered discards have measure $\lambda$ at least $\delta(j,m) \cdot \lambda(Q)/2 \geq \delta(j,m)/2$. By \eqref{eq:measures}, their measure $\mu$ is at least $e^{-2h_0} \cdot \delta(j,m)/2$.

    In both phases, the lemma holds with $\delta(k,m) \define e^{-2h_0} \cdot \min_{0 \leq j<k} \delta(j,m)/2$, which depends on $k$ and $m$ only.
\end{proof}

%%%%%%%%%%%%%%%%%%%%%%%%%%%%%%%%%%%%%%%%%%%%%%%%%%%%%%%%%%%%%%%%%%%%%%%%%%%%%%%%%%%%%%%%%%%

\needspace{9\baselineskip}
\section{Reduction to a known budget\texorpdfstring{: proof of \cref{lem:budget}}{}}\label{sec:reduction}

In this section, we prove \cref{lem:budget}, which we restate below. First, we show that $\beta(\sigma)$ is at most a constant times the total cost of sufficiently many pairwise independent solutions. By a theorem of Sitters and Stougie~\cite{SitSto06}, it is sufficient that the cost of an algorithm is at most a constant times the sum of $\OPT$ and the total cost of such solutions. Next, we extend this theorem, so that the algorithm is compared to $\OPT+G$. Finally, we show how to guess the bound~$B$ and how to choose among the candidates.

\lemBudget*

\subsection{Bounding \texorpdfstring{$\beta$}{beta} by independent solutions}\label{sec:independent}

Let $T$ and $T'$ be free-start solutions for the same sequence that lead from $s$ to $t$ and from $s'$ to $t'$, respectively. Following~\cite{SitSto06}, we call them \emph{independent} if $\abs{T}+\abs{T'} < d(s,t') + d(s',t)$. For example, two solutions that are in the same configuration at some request are not independent, as by exchanging their remaining parts, we obtain paths from $s$ to $t'$ and from $s'$ to $t$ of the same total cost. The solutions $T$ and $T'$ are \emph{separated in coordinate~$i$} if their $i$-th servers are at different points at each request.

For $k=2$, the next observation is contained in~\cite[Section~3]{SitSto06}, and for every~$k$, it is shown in~\cite[Lemma~2.1]{FagZha26} for a slightly different notion of independence.

\begin{observation}[{\cite{SitSto06,FagZha26}}]\label{obs:separation}
    Two independent solutions are separated in some coordinate.
\end{observation}

\begin{proof}
    If the $i$-th servers of $T$ and $T'$ are at the same point at some request, then their total movement is at least $d_i(s_i,t'_i) + d_i(s'_i,t_i)$, as each of these two distances can be covered by going through this point. If this holds for every coordinate~$i$, then $T$ and $T'$ are not independent.
\end{proof}

We now combine independent solutions into one solution that uses fewer servers. This was done for $k=2$ in~\cite[Section~3]{SitSto06}, and for the weighted problem in~\cite[Lemma~3.1]{FagZha26}. We extend the main case of the arguments for $k=2$ in~\cite{SitSto06} and for $k=3$ in~\cite[Lemma~4.3]{FagZha26}, where the solutions are pairwise separated in one coordinate, and this coordinate is removed. To this end, we use Ramsey's theorem and \cref{lem:merging}.

\begin{corollary}\label{cor:independent}
    For every $k \geq 2$, there are constants $m \geq 2$ and $C \geq 1$ such that $\beta(\sigma) \leq C \cdot \sum_{a=1}^m \abs{T_a}$ for every sequence~$\sigma$ of requests for $k$ servers and all pairwise independent free-start solutions $T_1,\dots,T_m$ for~$\sigma$.
\end{corollary}

\begin{proof}
    Let $n$ and $C$ be the constants of \cref{lem:merging} for $k-1$ servers and $p=1$. By \cref{obs:separation}, every two of the solutions are separated in some coordinate. By Ramsey's theorem for $k$ colors, if $m$ is sufficiently large, then some $n$ of them are pairwise separated in the same coordinate~$i$. At each request, at most one of these $n$ solutions serves it in coordinate~$i$, and hence at least $n-1 \geq 1$ of them serve it in the remaining coordinates. The corollary follows by applying \cref{lem:merging} to the $k-1$ servers different from~$i$ and to the requests restricted to their coordinates.
\end{proof}

\needspace{7\baselineskip}
\subsection{The theorem of Sitters and Stougie}\label{sec:restart}

By the next lemma, to construct a competitive algorithm, it is sufficient to bound its cost by a constant times the sum of $\OPT$ and the cost of independent solutions. This lemma and \cref{obs:separation} apply to any finite number of servers, each moving in its own metric space, and to requests that are conditions on the positions of the servers, where each condition is a finite disjunction of conjunctions of the form ``server $i$ is at point~$p$''. The notions of a path, a solution and $\OPT$ extend to this case. We need this generality in the proof of \cref{lem:charge}, where a request additionally requires one of the servers to be at a given point.

\begin{lemma}[{Sitters and Stougie~\cite{SitSto06}}]\label{lem:restart}
    Fix $m \geq 2$, $c \geq 1$ and a class $\gC$ of sequences. Assume that an~online algorithm $A$ satisfies
    \begin{equation}\label{eq:restart}
        A(O,\sigma) \leq c \cdot \OPT(O,\sigma) + c \cdot \sum_{a=1}^m \abs{T_a}
    \end{equation}
    for every $O$, every $\sigma \in \gC$ and all pairwise independent free-start solutions $T_1,\dots,T_m$ for~$\sigma$. Then, there is a~strictly $R$-competitive algorithm on~$\gC$, where $R$ depends only on $c$ and~$m$.
\end{lemma}

In~\cite[Theorem~1]{SitSto06}, this result is stated for all sequences of requests from a given set, where a request is an arbitrary set of configurations, and the bound proven there contains no additive term. Its proof uses \eqref{eq:restart} only for segments of the input, and hence it holds for each class~$\gC$ that is closed under taking segments; see also~\cite[Theorem~2.2]{FagZha26}, where this is proven for a slightly different notion of independence. Sitters and Stougie also assume that certain minima are attained, which we verify at the end of \cref{sec:restart}.

\paragraph{Comparing to $\OPT$ plus an additional term.}

We need a variant of \cref{lem:restart} where the algorithm is compared to $\OPT + G$ for a superadditive function~$G$. We obtain it by adding a server whose movement is forced by the input and costs exactly~$G$. An additional server whose movement is forced by some of the requests is also used in~\cite[Section~5]{FagZha26}, but for a different purpose.

\needspace{13\baselineskip}
\begin{lemma}\label{lem:charge}
    Fix $m \geq 2$, $c \geq 1$, a class $\gC$ of sequences of requests, and a nonnegative superadditive function~$G$ with finite values on $\gC$ that can be computed online. Assume that an online algorithm $A$ satisfies
    \[
        A(O,\sigma) \leq c \cdot \bigl( \OPT(O,\sigma) + G(\sigma) \bigr) + c \cdot \sum_{a=1}^m \abs{T_a}
    \]
    for every $O$, every $\sigma \in \gC$ and all pairwise independent free-start solutions $T_1,\dots,T_m$ for~$\sigma$. Then, there is an online algorithm whose cost is at most $R \cdot (\OPT(O,\sigma) + G(\sigma))$ for every $O$ and every~$\sigma \in \gC$, where $R$ depends only on $c$ and~$m$.
\end{lemma}

\begin{proof}
    We add a server that moves on the real line; we call it the \emph{line server}. For a sequence $r^1,r^2,\dots$ from $\gC$, let $g_t \define G(r^1,\dots,r^t)$. We replace each request $r^t$ by the request $q^t$, which is served if one of the original servers serves $r^t$ and the line server is at~$g_t$. Let $\gC^+$ be the class of all sequences created in this way and of all their segments. We construct an algorithm $A^+$ that satisfies the assumption of \cref{lem:restart} on~$\gC^+$.

    Consider a segment $\sigma^+ = q^h,\dots,q^\ell$ and an initial configuration that consists of a configuration~$O$ of the original servers and a point of the line. Let $\sigma \define r^h,\dots,r^\ell$ and $\tau \define r^{h+1},\dots,r^\ell$. In the algorithm $A^+$, the line server moves to $g_t$ at each request~$q^t$. Let $K$ be its cost. The original servers serve $r^h$ by moving one server from $O$ to the closest point named by $r^h$, then they return to~$O$, and afterwards they follow~$A$ on the sequence~$\tau$. (If $h=\ell$, then $\tau$ is empty, and the cost of $A$ on it is~$0$.) We serve $r^h$ separately, as the line server may start at~$g_h$, and then its cost is an upper bound on $G(\tau)$, but not necessarily on~$G(\sigma)$. The optimal cost for $\sigma^+$ is $D^+ \define \OPT(O,\sigma) + K$. The cost of serving $r^h$ and returning to $O$ is at most $2 \cdot \OPT(O,\sigma)$. Furthermore, $\OPT(O,\tau) \leq \OPT(O,\sigma)$, and as $G$ is superadditive, $K \geq g_\ell - g_h \geq G(\tau)$.

    Let $T^+_1,\dots,T^+_m$ be pairwise independent free-start solutions for~$\sigma^+$, and let $T_a$ be the part of $T^+_a$ that describes the original servers. In all these solutions, the line server is at $g_h$ at the first request. Hence, as in the proof of \cref{obs:separation}, for every two of them, the total movement of their line servers is at least the contribution of the line to the sum of distances in the definition of independence. Therefore, the solutions $T_1,\dots,T_m$ are pairwise independent. If we omit the configurations chosen for $r^h$, we obtain solutions for~$\tau$ with the same endpoints, whose costs are not larger, and hence they are pairwise independent as well. By the assumption on $A$, the cost of $A^+$ is at most
    \[
        K + 2 \cdot \OPT(O,\sigma) + c \cdot \bigl( \OPT(O,\sigma) + K \bigr) + c \cdot \sum_{a=1}^m \abs{T_a}
        \leq (c+2) \cdot D^+ + c \cdot \sum_{a=1}^m \abs{T^+_a} .
    \]

    By \cref{lem:restart}, there is a strictly $R$-competitive algorithm on~$\gC^+$, where $R$ depends only on $c$ and~$m$. We run it with the line server starting at~$0$. As $0 \leq g_1 \leq g_2 \leq \dots$, the optimal cost for the whole input created from a sequence $\sigma \in \gC$ is $\OPT(O,\sigma) + G(\sigma)$, and the lemma follows by ignoring the line server.
\end{proof}

\paragraph{Attained minima in \cref{lem:restart}.}

The theorem of Sitters and Stougie~\cite{SitSto06} assumes that the minimum cost $W(s)$ of serving a sequence from a given initial configuration and ending at a configuration~$s$ is attained. This is true in our case, as a solution may move each server only to its initial point and to the points that appear in the conditions, except for the final movement to~$s$. Hence, there is a~finite set $Y$ of configurations such that $W(s) = \min_{t \in Y} (W(t)+d(t,s))$ for every~$s$. The proof in~\cite[Section~2]{SitSto06} also uses the minima of two functions: one is $W(s)+d(x,s)/m$ for a fixed configuration~$x$, and the other one, called a~potential, is defined on $m$-tuples of configurations. They are attained as well: if we replace a configuration~$s$ by a configuration $t \in Y$ for which $W(s) = W(t)+d(t,s)$, then neither of these functions increases. For the former function, this follows by the triangle inequality, and for the potential, by the choice of its coefficients in~\cite{SitSto06}. Similar arguments are given for $W$ and the former function for $k=2$ in~\cite[Section~3]{SitSto06}, and for all these minima and any number of servers in~\cite[Section~2]{FagZha26}.

\subsection{Guessing the cost\texorpdfstring{: proof of \cref{lem:budget}}{}}\label{sec:guessing}

The next lemma combines Lemmas~2.4 and~2.5 of Faghfoor Maghrebi and Zhang~\cite{FagZha26}, and its proof follows their proofs. The method of combining several algorithms into one goes back to the Min operator of Fiat, Rabani and Ravid~\cite{FiRaRa94}.

\begin{lemma}\label{lem:doubling}
    Let $\gC$, $a$ and $N$ be as in \cref{lem:budget}, and let $F$ be a nonnegative superadditive function with finite values on $\gC$ that can be computed online. Assume that the candidates from \cref{lem:budget} exist when its condition $\OPT(O,\sigma) + G(\sigma) + \beta(\sigma) \leq B$ is replaced by $\OPT(O,\sigma) + F(\sigma) \leq B$. Then, there is an online algorithm whose cost is at most $8a \cdot N \cdot (\OPT(O,\sigma) + F(\sigma))$ for every $O$ and every $\sigma \in \gC$.
\end{lemma}

\begin{proof}
    Let $Q(\tau) \define \OPT(O,\tau) + F(\tau)$. If $\tau$ is a segment of $\sigma \in \gC$, then $Q(\tau) \leq Q(\sigma)$. Indeed, if we remove from a solution for $\sigma$ the configurations chosen for the requests outside of~$\tau$, we obtain a solution for $\tau$ whose cost is not larger, and $F$ is nonnegative and superadditive.

    We process the input in phases. Each phase starts at configuration $O$ and has a budget~$B$. We maintain the invariant that $Q(\tau) \leq B$, where $\tau$ is the sequence of requests of the phase so far. The first phase has budget $B=0$, and we stay at $O$ in this phase. This serves all its requests, as $\OPT(O,\tau)=0$. If the next request $r$ would violate the invariant, i.e., if $Q(\tau r) > B$, we end the phase, return to~$O$, and start a new phase with budget $2 \cdot Q(\tau r) > 0$ and with $r$ as its first request. The invariant holds for the new phase, as $Q(r) \leq Q(\tau r)$.

    In a phase with budget $B>0$, we simulate new copies of the $N$ candidates for $O$ and~$B$ on the requests of the phase. We call an algorithm \emph{alive} if it has not failed and its cost so far, including serving the current request, is at most $a \cdot B$. An algorithm that is not alive never becomes alive again. By the invariant and the assumption of the lemma, some algorithm is alive after each request of the phase. At the first request of the phase, we choose any algorithm that is alive, and we follow it as long as it is alive. Whenever it is no longer alive, we choose another algorithm that is alive, and we move to its current configuration, which serves the current request.

    We follow each algorithm during at most one time period of the phase. By the triangle inequality, we may assume that each period starts and ends at~$O$. Moving from $O$ to the configuration of the algorithm and then following it costs at most $a \cdot B$ in total. Returning to $O$ costs at most $a \cdot B$ as well, as the algorithm reached the last configuration of the period while it was alive. Hence, a phase with budget $B$ costs at most $2a \cdot N \cdot B$, including the return to~$O$. Each budget is at most $2 \cdot Q(\sigma)$, and it is more than twice the previous one. Therefore, the sum of all budgets is at most $4 \cdot Q(\sigma)$, which concludes the proof.
\end{proof}

\begin{proof}[Proof of \cref{lem:budget}]
    Let $\gC'$ be the class of all sequences $\sigma \in \gC$ with $\beta(\sigma) < \infty$. As $\beta$ is nonnegative and superadditive, $\gC'$ is closed under taking segments. By \cref{lem:doubling} applied to the class $\gC'$ and the function $G+\beta$, there is an online algorithm $A$ whose cost on every $\sigma \in \gC'$ is at most
    \[
        8a \cdot N \cdot \bigl( \OPT(O,\sigma) + G(\sigma) + \beta(\sigma) \bigr) .
    \]
    We use $A$ for all sequences from~$\gC$: once $\beta$ becomes infinite, $A$ serves the remaining requests arbitrarily.

    Let $m$ and $C$ be the constants of \cref{cor:independent}, and let $T_1,\dots,T_m$ be pairwise independent free-start solutions for a sequence $\sigma \in \gC$. Then, $\beta(\sigma) \leq C \cdot \sum_{b=1}^m \abs{T_b} < \infty$, and hence $\sigma \in \gC'$ and the cost of $A$ on $\sigma$ is at most
    \[
        8a \cdot N \cdot \bigl( \OPT(O,\sigma) + G(\sigma) \bigr) + 8a \cdot N \cdot C \cdot \sum_{b=1}^m \abs{T_b} .
    \]
    Therefore, the lemma follows by \cref{lem:charge} applied to the constant $c = 8a \cdot N \cdot C$.
\end{proof}

%%%%%%%%%%%%%%%%%%%%%%%%%%%%%%%%%%%%%%%%%%%%%%%%%%%%%%%%%%%%%%%%%%%%%%%%%%%%%%%%%%%%%%%%%%%

\section*{AI disclosure}

We used large language models, GPT-6 (OpenAI) and Claude (Anthropic), for help in extending the construction of Sitters and Stougie~\cite{SitSto06} from two servers to a larger number of servers and in developing the proof arguments, and for drafting the text. We take full responsibility for the content of this paper.

\bibliographystyle{alphaurl}
\bibliography{references}

\end{document}